\documentclass[12pt,a4paper]{article}

\usepackage{amssymb}
\usepackage{amsfonts}
\usepackage{amsmath}
\usepackage{amsthm}
\usepackage{latexsym}
\usepackage{fullpage}
\usepackage{authblk}
\usepackage{url}

\DeclareMathOperator{\ev}{ev}
\DeclareMathOperator{\totdeg}{tot.deg}
\DeclareMathOperator{\wH}{w_H}
\DeclareMathOperator{\dH}{d_H}
\DeclareMathOperator{\aff}{AGL}
\DeclareMathOperator{\Span}{Span}

\newcommand{\zed}{\mathbb{Z}}
\newcommand{\ef}{\mathbb{F}}
\newcommand{\efp}{\ef_p}
\newcommand{\efq}{\ef_q}

\newcommand{\efqm}{\ef_{q^m}}

\newcommand{\rs}{\mathsf{RS}}
\newcommand{\cg}{C_G}
\newcommand{\ch}{C_H} 
\newcommand{\kg}{k_G}
\newcommand{\kh}{k_H}
\newcommand{\rg}{r_G}
\newcommand{\rh}{r_H}

\newcommand{\aeckt}{\mathrm{AEC_{KT}}}
\newcommand{\aec}{\mathrm{AEC_{unif}}}

\newcommand{\enc}{\mathrm{enc}}

\newtheorem{definition}{Definition}
\newtheorem{theorem}[definition]{Theorem}
\newtheorem{proposition}[definition]{Proposition}
\newtheorem{corollary}[definition]{Corollary}
\newtheorem{lemma}[definition]{Lemma}
\newtheorem{remark}[definition]{Remark}

\newtheorem*{remarknn}{Remark}

\title{Algebraic Expander Codes with Uniform Local Codes}
\author[1]{Amit Berman}
\author[1]{Yaron Shany}
\author[2,1]{Itzhak Tamo}
\affil[1]{Samsung  Semiconductor Israel R\&D Center, 146 Derech
Menachem Begin St., Tel Aviv 6492103, Israel. Emails: \{amit.berman,
yaron.shany\}@samsung.com} 
\affil[2]{Department of Electrical Engineering-Systems, Tel Aviv
University, Tel Aviv 6997801, Israel. Email: zactamo@gmail.com}

\date{\today}

\begin{document}

\maketitle

\begin{abstract}
Algebraic expander codes were recently introduced by Kopparty and Tamo
\cite{KT26} as an explicit construction of expander codes with a
provably positive asymptotic rate even in the non-trivial regime of
low-rate local codes. A key feature of the construction of \cite{KT26}
is the global definition of the codes, which departs from the standard
expander-code construction in which the graph and local codes are
chosen separately. The current paper is motivated by two main
questions: whether the rate lower bounds of \cite{KT26} can be
improved, and whether their global construction is necessary for
achieving positive asymptotic rate. To answer these questions,
we construct algebraic expander codes with the same underlying graph
as in \cite{KT26}, but with uniform local codes, that is, with the
same local code for all left vertices, and similarly for right
vertices. As a result, we obtain a substantially stronger lower bound on
the rate, with a simpler proof: essentially, the proof
is based on the embedding of the product of a punctured Reed--Muller
code and a Reed--Solomon code in the global code. We also present an improved
instantiation for the case where the additive group of the
construction is a vector space that need not be a field, requiring a
smaller ambient field (i.e., smaller alphabet size); with the current
instantiation, the ambient field size is polynomially sublinear in the code length. An interesting conclusion is that while one local code
must be a Reed--Solomon code in our present proof of the rate lower
bound, the other local code may be an arbitrary linear code. On the
negative side, we show that for both the original construction of
\cite{KT26} and the current construction with uniform local codes, the
``natural tester'' fails strong soundness for fixed local rates in $(0,1)$. Moreover, it fails ordinary soundness
for every fixed distance threshold below the asymptotic expander-based
lower bound on the relative minimum distance of the codes.  
\end{abstract}

\section{Introduction}\label{sec:intro}
A recurring theme in coding theory is the construction of long codes from
simple local constraints. In graph-based constructions, the coordinates
of a global code are organized by a graph,
and the symbols associated with each local neighborhood are required to
form a codeword of a prescribed local code; this point of view goes back
to Tanner \cite{Tan81}. When the underlying graph has strong expansion
properties, such local constraints can enforce useful global properties.
In particular, expander codes provide asymptotically good families of
codes while retaining a local structure that can be exploited by
efficient decoding algorithms \cite{SS96}.

More recently, high-dimensional expanders and related constructions have
provided a setting for further local-to-global constructions in coding
theory. Dinur, Evra, Livne, Lubotzky, and Mozes constructed locally
testable codes with constant rate, constant relative distance, and
constant query complexity using two-dimensional left-right Cayley
complexes, thereby resolving the long-standing $c^3$ problem
\cite{DELLM26}. Dinur, Liu, and Zhang \cite{DLZ25} constructed Tanner
codes on high-dimensional expanders whose local constraints are
Reed--Solomon codes. Their dimension analysis goes beyond direct
constraint counting: by exhibiting global codewords arising from
low-degree multivariate polynomials, they obtain a lower bound in terms
of the dimension of a Reed--Muller code, and in particular a nontrivial
lower bound on the global dimension even when the local codes have
arbitrarily small rate. These results illustrate how additional
algebraic and combinatorial structure can create substantial
dependencies among local constraints.

For ordinary Tanner codes on bipartite graphs, the standard rate
analysis has a well-known limitation. If the local codes on the two
sides of the graph have rates $r_L$ and $r_R$, respectively, a direct
count of the local parity constraints gives the global-rate lower bound
$R\geq r_L+r_R-1$. In particular, when the two local rates are equal to
$r$, this argument gives no positive-rate guarantee for $r\leq 1/2$.
Kopparty and Tamo \cite{KT26} recently introduced algebraic expander
codes, showing how to overcome this limitation in a graph-based
construction with Reed--Solomon local constraints. Their codes have
positive asymptotic rate and relative distance for every fixed local
rate $r\in(0,1)$, including $r\leq1/2$. 

A key feature of their
construction is that the graph and the local constraints are not chosen
independently: both arise from a common algebraic structure.
In detail, the construction of \cite{KT26} differs in an important way from the
usual Tanner-code framework. Rather than fixing one local code on each
side of the graph, the local Reed--Solomon codes vary with the vertices
and are defined together with the graph through the underlying algebraic
construction. 
This raises two natural questions:
\begin{enumerate}
    \item Is such a
globally coordinated choice of local codes necessary in order to obtain
positive asymptotic rate when the local rates are small, or can the same
phenomenon already occur with uniform local codes, as in the standard
Tanner-code setting?

  \item Can one obtain stronger lower bounds on the
global rate by exploiting more explicitly the dependencies among the
local constraints?
\end{enumerate}

In \cite{KT26}, the algebraic construction starts from two
subgroups of the affine group $\operatorname{AGL}(1,F)$ (for a suitable finite field $F$), one consisting
of pure translations and the other of pure scalings. The group generated
by these two subgroups gives rise to the bipartite coset graph underlying
the construction. Our starting point is to keep this coset graph,
while replacing the vertex-dependent local codes by two fixed
Reed--Solomon codes, one on each side of the graph. We show that in this setup, codewords can be represented as
matrices that satisfy column constraints, and, after suitably permuting the coordinates in each column, also row constraints. The column constraints are given by a fixed code, which is itself a direct product of copies of a Reed--Solomon code, and the  post-permutation row constraints are given by another
fixed Reed--Solomon code. Thus the column and row constraints refer to
two different coordinate arrangements, rather than to the simultaneous
row and column constraints of a product code.

The dimension analysis is guided by a matrix viewpoint. In the special
case where the row local code has dimension one, the row
constraints force all rows in the corresponding representation to be
constant, so that the codeword is determined by a single column. The
remaining local constraints then become a structured family of linear
conditions on this column. We show that the space satisfying
these conditions contains a naturally embedded punctured Reed--Muller
code, which yields the basic rate lower bound. A separate lifting argument extends this bound to arbitrary dimension of
the row local code, ultimately yielding an embedding of the product
of a punctured Reed--Muller code and a Reed--Solomon code into the
global code.

\subsection*{Our results}
Our main result is that the uniform local-code construction described
above retains the positive-rate phenomenon of algebraic expander codes, and, in fact, results in a substantially higher lower bound on the dimension than that of \cite{KT26}.
For local Reed--Solomon codes of rates $\rg$ and $\rh$, our dimension
argument gives the lower bound
$$
R \geq \frac{\rh\rg^\ell}{\ell!},
$$
on the global rate, where $\ell$ is a parameter of the algebraic construction. In
particular, this bound is positive for arbitrary fixed
$\rg,\rh\in(0,1)$. In the two explicit instantiations below, the
underlying graphs are spectral expanders with second normalized
singular value tending to zero. Consequently, the standard
expander-code distance argument gives
$$
\delta \geq (1-\rg)(1-\rh)-o(1),
$$
where $\delta$ is the global relative minimum distance.

Similarly to \cite{KT26}, we give two explicit instantiations. In the
first, for a prime power $q$, the additive subgroup is an $\efq$-vector space that need not
itself be a field. Although this is analogous at a high level to the
first instantiation of \cite{KT26}, our vector-space construction is
different. In particular, this difference allows our code, for the
natural choice $\ell=m$,\footnote{Here, $m$ is an additional parameter of the algebraic construction, see below.} to be defined over the field
$\ef_{q^{m^2}}$, whose size is
$N^{m/(m+1)+o(1)}$, polynomially sublinear in the global length $N$; see Table \ref{table:intro-comparison} for a comparison to \cite{KT26}. The
corresponding rate lower bound for equal local rate $r$ is
$r^{m+1}/m!$, compared with $r^{2m+1}/(2m+1)!$ in the first
instantiation of \cite{KT26}.

In the second instantiation, the additive subgroup is itself a field,
making the construction closer in spirit to the second instantiation of
\cite{KT26}. There is nevertheless one difference: for simplicity, our scaling subgroup is the full multiplicative group of
the corresponding subfield, whereas the stated second instantiation of
\cite{KT26} uses a fixed-index multiplicative subgroup. For the natural
choice $\ell=m+1$, our construction is defined over
$\ef_{q^{m(m+1)}}$, of size $N^{m/(m+1)+o(1)}$, compared with
$q^{2m(m+1)}=N^{2m/(m+1)+o(1)}$ in \cite{KT26}. Our rate lower bound for equal local rate $r$ is
$r^{m+2}/(m+1)!$, compared with
$r^{2m+2}/(2m+1)!$ for the case $\gamma=1$ in
\cite{KT26}.\footnote{Although the second instantiation of
\cite{KT26} is stated for $\gamma\in(0,1)$, the same analysis extends
to the case $\gamma=1$.}

Table~\ref{table:intro-comparison} summarizes the resulting parameters
and compares them with the corresponding instantiations of
\cite{KT26}.

\begin{table}[h]
\centering
{\small
\begin{tabular}{|c|c|c|c|c|c|}
\hline
Instantiation &{\bf Rate} $\geq$ & Length $N$& {\bf Field size} & Left, right deg. & rel.~min.~dist.\\
\hline
\cite{KT26}, \#1 & $\frac{r^{2m+1}}{(2m+1)!}$ &
$q^{m^2}(q^m-1)$ 
& $\begin{array}{c} \leq q^{m(m+1)p^{m}}\\\leq N^{p^m+o(1)}\end{array}$ &
$\begin{array}{c}
\text{both}\\N^{\frac{1}{m+1}+o(1)}\end{array}$ & $\begin{array}{c}
\geq(1-r)^2\\-o(1)\end{array}$\\   
\hline
\cite{KT26}, \#2 & $\frac{\gamma^{2m}r^{2m+2}}{(2m+1)!}$ &
$\begin{array}{c}\gamma q^{m(m+1)}\cdot\\(q^{m+1}-1)\end{array}$ 
& $\begin{array}{c} q^{2m(m+1)}\\=N^{\frac{2m}{m+1}+o(1)}\end{array}$ &
$\begin{array}{c}
N^{\frac{m}{(m+1)^2}+o(1)},\\N^{\frac{1}{m+1}+o(1)} \end{array}$ &
$\begin{array}{c} \geq (1-r)^2\\-o(1)\end{array}$\\  
\hline
\begin{tabular}{c}
This work,\\ \#1,
 $\ell=m$
\end{tabular} & $\frac{r^{m+1}}{m!}$ &
$q^{m^2}(q^m-1)$ &
$\begin{array}{c} q^{m^2}\\=N^{\frac{m}{m+1}+o(1)} \end{array}$ &
$\begin{array}{c}\text{both}\\N^{\frac{1}{m+1}+o(1)} \end{array}$ &
$\begin{array}{c} \geq(1-r)^2\\-o(1)\end{array}$ 
\\
\hline
\begin{tabular}{c}
This work,\\ \#2,
 $\ell=m+1$
\end{tabular} & $\frac{r^{m+2}}{(m+1)!}$ & $\begin{array}{c}q^{m(m+1)}\cdot \\ (q^{m+1}-1)\end{array}$&
$\begin{array}{c}q^{m(m+1)}\\=N^{\frac{m}{m+1}+o(1)}\end{array}$ &
$\begin{array}{c}N^{\frac{m}{(m+1)^2}+o(1)},\\N^{\frac{1}{m+1}+o(1)}\end{array}$
& $\begin{array}{c} \geq (1-r)^2\\-o(1)\end{array}$
\\
\hline
\end{tabular} 
}
\caption{Comparison of the current results with those of \cite{KT26}
for equal local rate $r$. Here, $q$ is a power of a prime $p$, and is a
design parameter. In the second instantiation of \cite{KT26},  
$\gamma\in(0,1)$ is the fixed constant determining the index of the
multiplicative subgroup. In the instantiations of \cite{KT26}, $m$ is a positive integer, while in the instantiations of the current paper, $\ell,m$ are two positive integers that may be chosen freely in Instantiation 1, and must be relatively prime in Instantiation 2.}  
\label{table:intro-comparison}
\end{table}

As in \cite{KT26}, the local degrees in both of our instantiations are
only polynomially sublinear in the block length; in particular, they
are not constant, or even polylogarithmic in $N$.

While our main results concern the classical coding-theoretic parameters of
rate and minimum distance, we also consider the question of local
testability, raised in the concluding section of \cite{KT26}. We study the
natural local tester associated with these codes: choose one of the two
sides at random, choose a local constraint on that side uniformly, and
test whether it is satisfied. For fixed local rates in $(0,1)$, we construct words that remain at constant relative distance
from the code while the rejection probability of this tester tends to
zero. Thus the natural tester fails strong soundness. More strongly, it
fails ordinary soundness for every fixed distance threshold below the
asymptotic expander-based lower bound on the relative minimum distance.
The same argument applies both to our uniform construction and to the
original algebraic expander codes of \cite{KT26}.

\subsection*{Paper organization}
Section \ref{sec:prelim} includes some notation and background results
that are required for the rest of the paper. The original definition of
algebraic expander codes from \cite{KT26} is then recalled in Section
\ref{sec:aec}. In Section \ref{sec:constlocal}, we define algebraic
expander codes with uniform local codes and present the matrix-based
definition. Sections \ref{sec:lbounds} and \ref{sec:explicit} are the
heart of the paper; the first presents a lower bound on the dimension in
the rather general framework of {\it admissible triples}, while the
second presents the two concrete instantiations discussed above.
Finally, Section \ref{sec:conc} includes some conclusions and open
questions for future research. The paper is supplemented by Appendix
\ref{app:tester}, in which it is proved that the natural local tester
fails for both the current uniform construction and the original
construction of \cite{KT26}.

\section{Preliminaries}\label{sec:prelim}
For a prime power $q$, we write $\efq$ for the finite field of $q$
elements. For a field $K$, $K^*:=K\smallsetminus\{0\}$ stands for the
multiplicative group of $K$.

\subsection{Reed--Solomon codes}
Let $F$ be a finite field, let $A\subseteq F$ be some non-empty subset
of size $n:=|A|$, and let $k\leq n$ be a non-negative integer. The {\bf
Reed--Solomon (RS)} code $\rs_F(A,k)$ is defined as
$$
\rs_F(A,k):=\big\{f\colon A\to F\big|f\text{ is a polynomial
function over $F$ of degree }<k\big\}.
$$
It is easily verified that $\rs_F(A,k)$ is an $F$-vector space of dimension $k$ and minimum Hamming distance $n-k+1$ for $1\leq k \leq n$. We note that when $k=1$, $\rs_F(A,k)$ is just the repetition code,
whose codewords are all constant functions $A\to F$.

When a concrete coordinate ordering is required, it will be assumed that
the $n$ elements of $A$ are indexed as $a_1,\ldots, a_n$, so that we
can think of $\rs_F(A,k)$ as
$$
\big\{(f(a_1),f(a_2),\ldots,f(a_n))\big| f\in F[X],\ \deg(f)<k\big\}.
$$
For simplicity, when the underlying field $F$ is clear from the
context, we simply write $\rs(A,k)$ for $\rs_F(A,k)$.

\subsection{Semidirect products}\label{sec:sprod}
Let $T$ be a group written multiplicatively, and let $N$ be a
{\bf $T$-module}, by which we mean that $N$ is a left module
over the group ring $\zed T$ (in particular, the underlying
additive group of $N$ is abelian).\footnote{Recall that the elements
of $\zed T$ are all formal sums $\sum_{t\in T}m_t t$, with the
$m_t$ integers and almost all
$m_t$ zero. Addition is componentwise, and multiplication is
convolution; see, e.g., \cite[Sec.~8.1]{Rot02}.} The {\bf semidirect
product} of $N$ by $T$, denoted by $N\rtimes T$, has as underlying
set the Cartesian product $N\times T$, but the binary operation is
defined as $(n,t)(n',t'):=(n+tn',tt')$. The identity element is
$(0,1)$, and the inverse of $(n,t)$ is $(-t^{-1}n,t^{-1})$; see, e.g.,
\cite[Sec.~10.2]{Rot02}.\footnote{Semidirect products can also be
defined when $N$ is not abelian, but the above definition suffices for
our purposes.} For convenience, we will sometimes use an additive
notation, and write $(n,t)+(n',t')$ for $(n,t)(n',t')$.

We note that $N$ is embedded (as a group) in $N\rtimes T$ by the map
$i\colon n\mapsto (n,1)$. Similarly, $T$ is embedded in $N\rtimes T$ by
$j\colon t\mapsto (0,t)$. These embeddings allow us to think of $N,T$
as subgroups of $N\rtimes T$. It will be helpful to note the following
simple fact: as $i$ is a group homomorphism, we have $\sum_k
a_k(n_k,1)=(\sum_k a_kn_k,1)$ for integers $a_k$ and for $n_k\in N$.

Consider a subgroup $G$ of $N$ (not
necessarily a $T$-submodule), and a subgroup $H$ of
$T$. It will be useful to specify the subgroup of $N\rtimes T$
generated by $i(G)\cup j(H)$. Note that $N$ is automatically 
also an $H$-module. The following proposition is essentially Theorem
3.1 of \cite{KT26}. We include its simple proof for completeness.

\begin{proposition}[Theorem 3.1 of \cite{KT26}]\label{prop:subgroup} 
With the above notation, let $G^+$ be the $H$-submodule of $N$
generated by $G$. Then the subgroup of $N\rtimes T$
generated by $i(G)\cup j(H)$ is $G^+\rtimes H$.
\end{proposition}

\begin{proof}
Let $A$ be the subgroup generated
by $i(G)\cup j(H)$. For all $g\in G$ and $h\in H$, since
$(g,1),(0,h),(0,h^{-1})\in A$, it follows that
$(0,h)(g,1)(0,h^{-1})=(hg,1)\in A$, and therefore also all integer
linear combinations of such expressions, so that
$i(G^+)\leq A$. Since $(g^+,1)(0,h)=(g^+,h)$ for $g^+\in
G^+,h\in H$,
we obtain that $G^+\rtimes H\leq A$. On the other hand, $G^+\rtimes
H$ is a subgroup including $i(G),j(H)$, and since $A$ is the
intersection of all such subgroups, it also holds that $G^+\rtimes
H\geq A$. 
\end{proof}

\subsection{The general affine group}\label{sec:agl}
Let $K$ be a field. The set of affine transformations $\{x\mapsto
ax+b|a\in K^*, b\in K\}$ becomes a group with the binary operation
being function composition, and this group is the {\bf general affine
group} of $K$, $\aff(1,K)$. Since $(x\mapsto a'x+b')\circ (x\mapsto
ax+b)=(x\mapsto a'ax+b'+a'b)$, this group is evidently isomorphic to the
semidirect product $K\rtimes K^*$, through $(x\mapsto
ax+b)\leftrightarrow (b,a)$. Note that here, the $K^*$-module
structure of $K$ comes from field multiplication.

In this paper, we are interested in the case where $K=\ef_Q$, with
$Q=p^a$ for some prime $p$ and some positive integer $a$.
Let $G$ be a subgroup of the
additive group of $\ef_Q$, and let $H$ be a subgroup of $\ef_Q^*$.
We will be 
particularly interested in the subgroup of $\ef_Q\rtimes \ef_Q^*$ generated by
$i(G)$ and $j(H)$. The following proposition is essentially Lemma 3.2
of \cite{KT26}. Again, we include its simple proof for completeness.

\begin{proposition}[Lemma 3.2 of \cite{KT26}]\label{prop:fph}
With the above notation, the $H$-submodule $G^+$ generated by $G$ is
$S:=\Span_{\efp(H)}(G)$.\footnote{Here, $\efp(H)$ stands for the
subfield of $\ef_Q$ generated by $\efp\cup H$.} If $G$ is also a vector
space over a subfield $\efq$ of $\ef_Q$, then it
holds that $S=\Span_{\efq(H)}(G)$. 
Consequently, the subgroup of $K\rtimes K^*$
generated by $i(G)$ and $j(H)$ in $K\rtimes K^*$ is $S\rtimes H$.  
\end{proposition}

\begin{proof}
The last assertion follows at once from Proposition
\ref{prop:subgroup}. 

For the first assertion, observe first that $G^+$ consists of all
finite sums $\sum_{i}\big(\sum_j m_{ij} h_{ij}\big) g_i$
with all the $g_i$ in $G$, all the $h_{ij}$ in $H$ and all $m_{ij}$
integers. Since the characteristic is $p$, we can clearly take all
$m_{ij}$ in $\efp$. To complete the proof of the first
assertion, it is therefore sufficient to show that the set of all
finite sums $\sum_j m_{j} h_{j}$ with all $m_j\in \efp$ and all
$h_j\in H$ is in fact the field $\efp(H)$. Since $H$ is finite and all
its elements are algebraic over $\efp$,  it holds that
$\efp(H)=\efp[H]$, the ring of polynomials in the elements of $H$ with
coefficients in $\efp$. But $H$ is a multiplicative group, so that
every monomial in the elements of $H$ is itself an element of $H$, as
required. 

Suppose now that $G$ is a vector space over a subfield $\efq$ (where
scalar multiplication is the multiplication of $\ef_Q$). We have to
prove that $\Span_{\efp(H)}(G)=\Span_{\efq(H)}(G)$. The inclusion
$\subseteq$ is clear. For the reverse inclusion, observe that a general
element $\zeta$ of the right-hand side has the form $\sum_{i}\big(\sum_j u_{ij}
h_{ij}\big) g_i$, with all the $g_i$ in $G$, all the $h_{ij}$ in $H$
and all $u_{ij}$ in $\efq$, since, as above, a monomial in the elements
of $H$ is itself an element of $H$. But
$$
\sum_{i}\big(\sum_j u_{ij} h_{ij}\big) g_i=
\sum_{i,j}u_{ij}h_{ij}g_i=\sum_{i,j}h_{i,j}\tilde{g}_{ij}, 
$$
with $\tilde{g}_{i,j}:=u_{ij}g_i\in G$. In this last form, it is clear
that $\zeta$ is also in $\Span_{\efp(H)}(G)$.
\end{proof}

\section{Algebraic expander codes}\label{sec:aec}
In this section, we recall the definition of algebraic expander codes
from \cite{KT26}. For simplicity, we focus only on the most
interesting case where there are no global constraints on top of the
graph-based definition. Also, we restrict attention to the case where
the two subgroups of $\aff(1,F)$ consist of pure translations and pure
scalings, since this is the only case for which
concrete instantiations with lower bounds on the dimension are presented
in \cite{KT26}.

Let $F$ be a finite field of characteristic $p$. As in Section
\ref{sec:agl}, we identify $\aff(1,F)$ with $F\rtimes F^*$, so that
the latter acts on $F$, and in fact, on any extensions of $F$, as
$(b,a)\cdot \alpha:=a\alpha+b$. When $\alpha$ is in some extension
field of $F$ and $U$ is a subset of $\aff(1,F)$, we write $U\cdot
\alpha:=\{u\cdot\alpha|u\in U\}$.  

Let $G$ be a subgroup of the additive group of $F$, let
$H$ be a subgroup of $F^*$, and let $A$ be the subgroup of $F\rtimes
F^*$ generated by $i(G)\cup j(H)$ (using the terminology of Section
\ref{sec:sprod}). Writing $S$ for the $H$-submodule of $F$ generated by
$G$, it follows from Proposition \ref{prop:subgroup} that $A=S\rtimes
H$. 

The construction of \cite{KT26} requires an element $\alpha$ with
a trivial stabilizer with respect to the action of $A$. For this, any
element $\alpha\notin S$ is sufficient, as we shall now verify. An
element $(s,h)\in A$ fixes $\alpha$ iff $h\alpha+s=\alpha$, iff 
$(1-h)\alpha =s$. If $h=1$, this forces $s=0$, so there is no
nontrivial stabilizer of this type. Otherwise, $1-h$ is a non-zero
element of $\efp(H)$, and the condition reads
$\alpha=(1-h)^{-1}s$. Since $S=\Span_{\efp(H)}(G)$ by Proposition
\ref{prop:fph}, $S$ is closed under multiplication by elements from
$\efp(H)$. It follows that if $\alpha$ has a non-trivial
stabilizer, then $\alpha\in S$. In fact, the converse also holds,
assuming $H$ is non-trivial (which we shall assume from this point
on): if  $\alpha\in S$, we may take $s=(1-h)\alpha$ for any $h\in
H\smallsetminus\{1\}$.  

Consequently, if $S=F$, we need to use an
extension field $F_+$ with $[F_+:F]\geq 2$, and we may then take any
$\alpha\in F_+\smallsetminus F$. We therefore let $F_+$ be either an
extension of $F$ of degree $\geq 2$ if $S=F$, or $F$ itself, otherwise. In
any of these cases, we fix some $\alpha\in F_+\smallsetminus
S$.\footnote{It should be noted that our field $F_+$ corresponds
to the ambient field denoted by $F$ in \cite{KT26}; here, $F$ denotes
a field containing both $G$ and $H$, which is typically taken to be
the smallest possible.}

Let us now recall the bipartite Tanner-style code
\cite{Tan81} definition of algebraic expander codes of
\cite[Sec.~2.6]{KT26}. We note that here and throughout, we assume
that there is no additional global degree constraint.\footnote{In the
terminology of \cite{KT26}, we assume that ``$D=n$''.} 

The first
ingredient is a bipartite graph $B(G,H)$, defined as follows. The set
$V_L$ of left
vertices is the set of right cosets of $i(G)$ in $A$, and the set
$V_R$ of right vertices is the set of right cosets of $j(H)$ in
$A$. The set of edges is $A$ itself, where for each $\sigma\in A$, there
is an edge connecting the left vertex $i(G)\sigma$ and the right vertex
$j(H)\sigma$. The resulting graph is biregular, with each left node
having degree $|G|$, and each right node having degree $|H|$. We also
note that, as explained in \cite[Remark 2.9]{KT26}, $B(G,H)$ 
has no parallel edges because $i(G)\cap j(H)$ is the trivial subgroup of
$F\rtimes F^*$.

The second ingredient is the family of local codes. A conceptual idea in
\cite{KT26} is to define the code globally, and as a result there are potentially 
as many local codes as there are vertices in $B(G,H)$. 

To define the local codes, we first fix local dimensions
(positive integers)
$\kg\leq |G|$ and $\kh\leq |H|$. By definition, the set of incident
edges of a left vertex $u=i(G)\sigma$ (for $\sigma\in A$) can be
identified with the coset $u$ itself, and therefore, since $\alpha$ has trivial stabilizer,
with the set
$u\cdot\alpha=(i(G)\sigma)\cdot \alpha$ of elements of $F_+$ obtained from
letting this coset act on $\alpha$. We can now define the
local code of $u$ to be
$C(u):=\rs_{F_+}(u\cdot\alpha,\kg)$. Similarly, a right vertex
$v=j(H)\sigma$ can be identified with $v\cdot \alpha=(j(H)\sigma)\cdot 
\alpha$, and the local code of $v$ is defined to be
$C(v):=\rs_{F_+}(v\cdot\alpha,\kh)$. The algebraic expander code
of \cite{KT26} can finally be defined as 
\begin{equation}\label{eq:aeckt}
\aeckt(\alpha,G,H,\kg,\kh):=\Big\{c\in F_+^A\Big|\forall u\in
V_L,c_{|u}\in C(u),\ \forall v\in V_R, c_{|v}\in 
C(v)\Big\}.
\end{equation}

\begin{remarknn}
{\rm
The definition in \cite{KT26} is more general,
allowing for two arbitrary subgroups of $\aff(1,F)$. However, both
instantiations of \cite{KT26}, with concrete lower bounds on the 
dimension, are of this form. For simplicity, we restrict attention
only to this definition.
}
\end{remarknn}

\section{Uniform local codes and a matrix-based definition}\label{sec:constlocal}
In this section, we move from the original definition of \cite{KT26},
with many different local codes, to a more standard Tanner-style
definition, with only two local codes, for left and right vertices. We
also describe the codes more explicitly, as a set of matrices
satisfying local column constraints and, after suitable permutations
in the columns, local row constraints. 

This alternative definition has two advantages. First, it is arguably
more intuitive: by analogy, one usually thinks of a product code as
the set of matrices whose columns belong to one local code and whose
rows belong to another, rather than through its Tanner graph.
Second, and more importantly, it is better suited to the
dimension analysis at the heart of this paper, since it exposes the
global code directly through structured column and row
constraints. Here, each presentation (Tanner graph/locally-constrained
matrices) has its advantage. The Tanner graph presentation is useful
for the expander-based lower bound on the minimum distance, while the
locally-constrained matrices presentation is useful for lower bounding
the dimension. 

Let us begin with a Tanner graph definition for the case of uniform
local codes. We maintain the terminology of the previous
section. Here, we will not need the element $\alpha$ and the field
$F_+$. Let $\cg:=\rs_F(G,\kg)$, $\ch:=\rs_F(H,\kh)$. The variant of
the algebraic expander codes with uniform local codes is defined as
\begin{equation}\label{eq:aec}
\aec(G,H,\kg,\kh):=\Big\{c\in F^A\Big|\forall u\in
V_L,c_{|u}\in \cg,\ \forall v\in V_R, c_{|v}\in 
\ch\Big\}.
\end{equation}
We note that in writing, e.g., $c_{|u}\in \cg$, we implicitly use the
identification of $u$ with $G$ through any choice of coset
representative (and similarly for right vertices and $H$). We defer
the concrete identifications to the matrix definition below.

Note that the same graph $B(G,H)$ is used for the uniform definition,
and the left (resp., right) local code has the same minimum distance as
all the left (resp., right) local codes in the original definition of
\cite{KT26} (Eq.~\eqref{eq:aeckt} above). Consequently, the expander-based
lower bound on the minimum distance of $\aec(G,H,\kg,\kh)$ is the same
as that of $\aeckt(\alpha,G,H,\kg,\kh)$.

To move to a matrix-based definition, we first recall that the
underlying set of $A=S\rtimes H$ is the Cartesian product $S\times H$,
so that codewords are matrices in $F^{S\times H}$. Next, it will be
useful to describe explicitly the right cosets of $i(G),j(H)$ in
$S\rtimes H$.  

For $(s_0,h_0)\in S\rtimes H$, 
$$
i(G)\cdot (s_0,h_0)=\{(g,1)\cdot(s_0,h_0)|g\in G\}=\{(g+s_0,h_0)|g\in G\}.
$$
So, in each column $h_0$, a
codeword of the global code is required to have a 
codeword of $\cg$ on each coset of $G$ in $S$ (see the precise
definition below).

Also, 
$$
j(H)\cdot(s_0,h_0)=\{(0,h)\cdot(s_0,h_0)|h\in H\}=\{(hs_0,hh_0)|h\in H\}.
$$
In particular, any element of $S\rtimes H$ is in the same right coset of an
element of the form $(s,1)$, and therefore any right coset of $j(H)$
in $A$ is of the form $\{(hs,h)|h\in H\}$ for some $s\in S$. Running
on distinct $s\in S$ results in distinct cosets.

Note that the $h$-th column of a matrix in $F^{S\times H}$ is a
function  $w_h\colon S\to F$. By the above description of right cosets
of $j(H)$, we see that a single local right check takes a
different entry $hs$ from different columns $h$. However, if we
appropriately permute each column, that is, if we replace $w_h$ by
$w_h\circ (s\mapsto hs)$ for all $h$, then the local right checks are on rows,
that is, each right check involves a single row $s$, which is required
to be in $\ch$. For a matrix $c\in
F^{S\times H}$ we write $\pi c$ for the matrix obtained by
permuting each column as above. 

In order to present an explicit matrix-based definition, we
assume fixed orderings $\{g_1,g_2,\ldots,g_{|G|}\}$ and
$\{h_1,h_2,\ldots, h_{|H|}\}$ of $G$ and $H$, respectively, and we
assume that the RS codes $\cg,\ch$ use these respective
evaluation orderings. Also, we fix  a complete set of representatives
$D\subseteq S$ for the quotient $S/G$ of abelian groups. 

We can now present an alternative definition of algebraic expander
codes with uniform local codes.
\begin{definition}\label{def:c}
{\rm With the above notation, let $\aec(G,H,\kg,\kh)\subseteq F^{S\times
H}$ be the space of all matrices $c\in F^{S\times H}$ that satisfy the
following two conditions: 
\begin{enumerate}

\item For all column $h$, and for all coset representative $d\in D$ , 
$(c(d+g_i,h))_i\in \cg$.

\item For all row $s$, $(\pi c(s,h_i))_i\in \ch$.

\end{enumerate}
}
\end{definition}

Using the comments preceding the definition, it is easily verified
that the code of Definition \ref{def:c} is identical to that of
\eqref{eq:aec}. 

Although our main focus is on the case of uniform local codes, it is
beneficial to present also a matrix-based definition for the
original non-uniform case (in particular, this will be useful
in Appendix \ref{app:tester}). In the following definition, we use the
same notation $\pi$ for a permutation on matrices over $F_+$ rather
than $F$. 

\begin{definition}\label{def:d}
{\rm With the above notation, let $\aeckt(\alpha,G,H,\kg,\kh)\subseteq (F_+)^{S\times
H}$ be the space of all matrices $c\in (F_+)^{S\times H}$ that satisfy the
following two conditions: 
\begin{enumerate}

\item For all column $h$, and for all coset representative $d\in D$ , 
$(c(d+g_i,h))_i\in \rs_{F_+}\big(\{h\alpha+d+g_i\}_i,\kg\big)$.

\item For all row $s$, $(\pi c(s,h_i))_i\in \rs_{F_+}\big(\{h_i\alpha+h_is\}_i,\kh\big)$.

\end{enumerate}
}
\end{definition}

Again, it is straightforward to verify that this definition results in the same
code as that of \eqref{eq:aeckt}.

\section{Lower bounds on the dimension}\label{sec:lbounds}
We maintain the terminology of the previous sections. In particular,
$F$ is a finite field, $G$ is a subgroup of the additive group of $F$,
$H$ is a subgroup of $F^*$, and $S$ is the $H$-submodule of $F$
generated by $G$. In this section, we prove a lower bound 
on the dimension of $\aec(G,H,\kg,\kh)$ for triples $(F,G,H)$ which we
call {\it admissible triples}. Such triples satisfy conditions that
ensure that $\aec(G,H,\kg,\kh)$ includes a permuted version of the
product of a punctured 
Reed--Muller code\footnote{For a finite field $K$ and integers $m\geq 1$ and
$0\leq r\leq m(|K|-1)$, the order $r$ {\it Reed--Muller}
code in $m$ variables over $K$ is the $K^m$-indexed evaluation
of all $m$-variable polynomials over $K$ with total degree at most
$r$. If the evaluation is indexed over a strict subset of $K^m$, the
code is a {\it punctured} Reed--Muller code.} and an RS
code, and therefore its dimension is lower bounded by that of the
product code. 

Before proceeding to defining and using admissible triples, we begin
with some general results. The following definition will be useful
for the dimension analysis.

\begin{definition}\label{def:vh}
For $h\in H$, let $V_h\subseteq F^{S}$ be the space of all functions
$w\colon S\to F$ with $(w(hd+hg_i))_i\in \cg$ for all $d\in D$. In
other words, $V_h$ is the direct product of $|S/G|$ copies of $\cg$, one
on each coset of $hG$ in $S$.
\end{definition}

Note that for $h=1$, $V_1$ is the column code in Definition
\ref{def:c}. Also, if $w_h\colon S\to F$ is the $h$-th column of $\pi
c$ for some $c\in F^{S\times H}$, then the de-permuted column is
$s\mapsto w_h(h^{-1}s)$. Equivalently, for $w_{h^{-1}}$, the
de-permuted column is $s\mapsto w_{h^{-1}}(hs)$.

\begin{lemma}\label{lemma:c1}
It holds that 
$$
\dim\Big( \aec(G,H,\kg,1)\Big)=\dim\Big( \bigcap_{h\in H} V_h\Big).
$$
\end{lemma}

\begin{proof}
Let $v\in F^S$ be some vector. To satisfy condition 2 of Definition
\ref{def:c}, we copy $v$ on all columns of an array $\pi c\in
F^{S\times H}$, and de-permute. After de-permuting, in column $h^{-1}$
we have the function
$s \mapsto v(hs)$. When the coordinate $s$ runs on a coset $d+G$,
the argument of $v$ runs on $hd+hG$, and this part of $v$ is
required to be in $\cg$. This requirement holds for all $d$ iff $v\in
V_h$. Condition 1 of Definition \ref{def:c} is therefore
satisfied iff $v\in \bigcap_h V_h$.
\end{proof}

The next theorem shows that if $\kg$ is fixed, moving from dimension
$1$ for $\ch$ to a general $\kh$ has the effect of multiplying the
global dimension by at least $\kh$.
\begin{theorem}[The effect of increasing $\kh$ on the
dimension]\label{thm:onetok} 
For all $\kg\leq|G|,\kh\leq |H|$, it holds that 
$$
\dim \Big(\aec(G,H,\kg,\kh)\Big)\geq \kh \cdot \dim
\Big(\aec(G,H,\kg,1)\Big). 
$$
\end{theorem}

\begin{proof}
Similarly to the lemma, we will start with $\kh$ information columns
for $\ch$, encode and de-permute to satisfy condition 2 of Definition
\ref{def:c}. We will then find sufficient conditions on these
information columns to assure that the resulting matrix
satisfies also condition 1. 

Let $a\in F^{|S|\times \kh}$ be some (information) matrix. Let $T\in
F^{\kh \times |H|}$ be a generator matrix for $\ch$. Consider the
array $\pi c:=a T$. In column $h^{-1}$, we have some linear
combination of the columns of $a$. Let $w_1,\ldots, w_{\kh}\in F^S$ be
the columns of $a$. De-permuting $\pi c$, we see in column $h^{-1}$ of
the resulting matrix $c$ a linear combination of columns $s\mapsto
w_j(hs)$. Similarly to the proof of Lemma \ref{lemma:c1}, if all the
$w_j$ are in $V_h$, column $h^{-1}$ of $c$ 
satisfies its part in condition 1 of Definition \ref{def:c}. So, if
all the $w_j$ are in $\bigcap_h V_h$, $c$ is certainly in
$\aec(G,H,\kg,\kh)$. Different choices of $a$ with all columns in $\bigcap_h
V_h$ result in different matrices $c$. Hence, we have an injection
$$
\Big(\bigcap_h V_h \Big)^{\kh}\to \aec(G,H,\kg,\kh).
$$
Using Lemma \ref{lemma:c1}, the assertion of the theorem follows.
\end{proof}

In view of Theorem \ref{thm:onetok}, there is an obvious interest in
lower bounding the dimension for the case where $\kh=1$. For
considering a general setup where a Reed--Muller-type argument works,
we introduce admissible triples.

\begin{definition}\label{def:admis}
{\rm
For a prime power $q$ and an integer $\ell\geq 1$, we call the triple
$(F,G,H)$ $(q,\ell)$-{\bf admissible} if the following conditions hold: 

\begin{enumerate}

\item $F$ is an extension of $\ef_{q^{\ell}}$, and
$H=\ef_{q^{\ell}}^*$. 

\item $G$ is an $\efq$-subspace of $F$.

\item Write $S$ for the $H$-submodule of $F$ generated by $G$. Then
for some basis $(c_0,\ldots,c_{\ell-1})$ of 
$\ef_{q^{\ell}}/\efq$, there exists an isomorphism $t\colon S\to
G^{\ell}$ of $\efq$-vector spaces such that for all $h\in
\ef_{q^{\ell}}$ and all $g\in G$,
$$
t(hg)=(\eta_0g,\ldots,\eta_{\ell-1}g),
$$
where $h=\sum_i\eta_i c_i$ with all $\eta_i$ in $\efq$.
\end{enumerate}
} 
\end{definition}  
We note that by Proposition \ref{prop:fph}, part 2 of the definition
assures that $S$ is indeed a vector space over $\efq$.

\begin{theorem}[Dimension bound for $\kh=1$]\label{thm:kone}
If $(F,G,H)$ is $(q,\ell)$-admissible, then for all $1\leq \kg\leq |G|$,  
$$
\dim\Big( \aec(G,H,\kg,1)\Big)\geq \binom{\ell+\kg-1}{\ell}\geq
\frac{\kg^{\ell}}{\ell!}.
$$
\end{theorem}

\begin{proof}
Let $W$ be the $F$-vector space of all polynomials in
$F[X_0,\ldots,X_{\ell-1}]$ of total degree at most $\kg-1$. We claim that
there is an $F$-linear injection $W\to \aec(G,H,\kg,1)$. To show this, for
$Q(X_0,\ldots,X_{\ell-1})\in W$, define 
$$
\ev(Q):=\{Q(t(s))\}_{s\in S}\in F^S,
$$
where $t\colon S\to G^{\ell}$ is the isomorphism from Definition
\ref{def:admis}. Let $\enc\colon F^S\to F^{S\times H}$ be the map that
first copies a vector from $F^S$ on all columns of a matrix $\pi c$,
and then de-permutes. As in the proof of Lemma \ref{lemma:c1},
$\enc(\ev(Q))\in \aec(G,H,\kg,1)$ iff $\ev(Q)\in \bigcap_h V_h$. Hence, to
establish the proof, we have to show that (1) the image of $\ev$ is in
$\bigcap_h V_h$ , and (2) $\ev\colon W\to F^S$ is injective. 

We first note that (2) follows from the Schwartz--Zippel lemma: by
the assumption on the isomorphism $t$, when $s$ runs on $S$, the
argument of $Q$ runs on $G^{\ell}$, and since $\totdeg(Q)<|G|$, $Q$ is in
the kernel iff it is the zero 
polynomial.\footnote{In detail, by the Schwartz--Zippel lemma, a non-zero
polynomial in $F[X_0,\ldots,X_{\ell-1}]$ of  total degree strictly
smaller than $|G|$ cannot correspond to the all-zero function on
$G^{\ell}$. Hence the kernel of the evaluation map is trivial, and
evaluation is injective.}  

For (1), let $Q\in W$ and $w:=\ev(Q)$. Fixing
$h\in H$ and $d\in D$, we have 
to show that $\big(w(hd+hg_i) \big)_i\in \cg$. Now, writing
$t(hd)=(\gamma_0,\ldots,\gamma_{\ell-1})\in G^{\ell}$ and $h=\sum_j
\eta_jc_j$ with all $\eta_j\in \efq$,  the argument of $Q$ for 
$s=hd+hg_i$  is 
$$
t(s) =t(hd)+t(hg_i)
=(\gamma_0+\eta_0g_i,\ldots,\gamma_{\ell-1}+\eta_{\ell-1}g_i). 
$$
Hence, if we define 
$$
f(X)=Q(\gamma_0+\eta_0X,\ldots,\gamma_{\ell-1}+\eta_{\ell-1}X),
$$
it follows that $\big(w(hd+hg_i) \big)_i$ is the evaluation vector of
$f$ on $G$, which is in $\cg$, as $\deg(f)\leq \totdeg(Q)\leq
\kg-1$. This proves (1).

We conclude that 
$$
\dim \Big(\aec(G,H,\kg,1)\Big)\geq \dim(W)=
\binom{\ell+\kg-1}{\ell}\geq 
\frac{\kg^{\ell}}{\ell!}, 
$$
which completes the proof.
\end{proof}

For the following corollary, we note that if $(F,G,H)$ is
$(q,\ell)$-admissible, then $|S|=|G|^{\ell}$, so that the length $N$
of $\aec(G,H,\kg,\kh)$ is given 
by
\begin{equation}\label{eq:n}
N=|S||H|=|G|^{\ell}|H|.
\end{equation}
Combining Theorems \ref{thm:onetok} and \ref{thm:kone}, we obtain the
following corollary.

\begin{corollary}\label{coro:main}
If $(F,G,H)$ is $(q,\ell)$-admissible, then for all $1\leq \kg\leq |G|$, $1\leq \kh\leq |H|$, 
\begin{equation}\label{eq:dimbound}
\dim\Big(\aec(G,H,\kg,\kh) \Big)\geq \frac{\kh\kg^{\ell}}{\ell!}.
\end{equation}
If $\rg:=\kg/|G|$, $\rh:=\kh/|H|$ are the rates of $\cg,\ch$ (resp.),
then the rate $R$ of $\aec(G,H,\kg,\kh)$ satisfies
\begin{equation}\label{eq:Rbound}
R\geq \frac{\rh\rg^{\ell}}{\ell!}
\end{equation}
\begin{proof}
The first assertion is clear. For the second assertion, divide the
dimension by the expression for $N$ from \eqref{eq:n}. 
\end{proof}

\end{corollary}

Some comments are in order.

\begin{enumerate}

\item {\bf For the dimension lower bound, $\ch$ need not be an RS
code.} Observing the proofs of Theorems \ref{thm:onetok} and
\ref{thm:kone}, we see that there is actually no need for $\ch$ to
be an RS code for Corollary \ref{coro:main} to hold; any $F$-linear code
of length $|H|$ and dimension $\kh$ would do. There is one subtlety
that needs to be considered, though: Lemma
\ref{lemma:c1} and Theorem \ref{thm:onetok} use the fact that for $\kh=1$,
$\ch$ is MDS (equivalently, its nonzero generator has weight
$|H|$). Otherwise, $\bigcap_{h\in H}V_h$ in 
Lemma \ref{lemma:c1} should be replaced by an intersection running
only over $h$ for which $h^{-1}$ is in the support of this generator, which may be a strict
subset of $H$. Nonetheless, the proof of
Theorem \ref{thm:onetok} still shows that 
$$
\dim\big(\aec(G,H,\kg,\kh)\big)\geq
\kh\dim\Big(\bigcap_{h\in H}V_h\Big),
$$
and also the proof of Theorem \ref{thm:kone} shows that
$\dim\big(\bigcap_{h\in H} V_h\big)\geq \kg^{\ell}/\ell!$. Therefore,
\eqref{eq:dimbound} and \eqref{eq:Rbound} hold in any case. 

\item{\bf The dimension lower bound relies heavily on the fact that
$\cg$ is an RS code.} Indeed, the argument of Theorem \ref{thm:kone}
uses the fact that a polynomial function of a low enough degree is a codeword
of $\cg$.

\item {\bf The dimension lower bound boils down to the embedding of a
product code in $\aec(G,H,\kg,\kh)$.} Observing the proof of Theorem
\ref{thm:onetok}, it can be seen that its bound is obtained by
starting with a matrix with all columns in $\bigcap_h V_h$, encoding each
row with a generator matrix of $\ch$, and then de-permuting
columns. Assuming for conceptual simplicity that row encoding is
performed with a systematic generator matrix, this amounts to the
standard ``first encode columns, then rows'' encoding of the product 
code\footnote{For two linear codes $C_1,C_2$ of length $n_1,n_2$,
respectively, over a finite field $K$, the {\it (tensor) product}
$C_1\otimes C_2$ of $C_1$ and $C_2$ is the set of all matrices in
$K^{n_1\times n_2}$ having all columns in $C_1$ and all rows in
$C_2$.} 
$(\bigcap_h V_h)\otimes \ch$. Also, the proof of Theorem
\ref{thm:kone} shows that the order $\kg-1$ punctured Reed--Muller
code in $\ell$ variables is included in $\bigcap_h V_h$, where
puncturing is related to evaluation on $G^{\ell}$ rather than on
$F^{\ell}$. So, all-in-all, a coordinate-permuted copy of this product
of the punctured Reed--Muller code and $\ch$ is included in
$\aec(G,H,\kg,\kh)$.  

\end{enumerate}

\section{Explicit instantiations}\label{sec:explicit}
Corollary \ref{coro:main} provides a lower bound on the dimension for
the case of admissible triples, but there is still a need to specify
such triples. Similarly to \cite{KT26}, in this section we present
two explicit instantiations, one in which $G$ is a vector space that is in
general not a field, and the other in which $G$ is a field. It should
be noted that our construction for the case where $G$ is not a field
is more flexible than that of \cite{KT26}, and requires a smaller
finite field. 

\subsection{Instantiation 1: $G$ is a vector space that need not be a field}
For a prime power $q$ and positive integers $\ell,m$, let
$F:=\ef_{q^{\ell m}}$. Note that we do \emph{not} require that
$\ell,m$  are relatively prime; in fact, a particularly useful
application is the case $\ell=m$. To ensure that $H$ below is
non-trivial, we also require $q^{\ell}>2$.

Define $H:=\ef_{q^{\ell}}^*\subseteq F$, and let
$(b_0,\ldots,b_{m-1})$ be a basis for $F/\ef_{q^{\ell}}$. Now we take
$$
G:=\Span_{\efq}(b_0,\ldots,b_{m-1})
$$
(note that the span is over $\efq$).
Since the $b_i$ are linearly independent over $\ef_{q^{\ell}}$
and therefore over $\efq$, $G$ is clearly an $\efq$-space of dimension
$m$. Let $S$ be the $H$-submodule of $F$ generated by $G$. Then by
Proposition \ref{prop:fph}, 
$$
S=\Span_{\efq(H)}(G)=\Span_{\ef_{q^{\ell}}}(b_0,\ldots,b_{m-1}) = F.
$$

\begin{lemma}\label{lemma:isom}
The triple $(F,G,H)$ of Instantiation 1 is $(q,\ell)$-admissible. 
\end{lemma}

\begin{proof}
The first two conditions of Definition \ref{def:admis} evidently hold,
and it therefore remains to prove the existence of the isomorphism $t\colon S\to G^{\ell}$.

Fix any basis $(c_0,\ldots,c_{\ell-1})$ for $\ef_{q^{\ell}}/\efq$, and
note that $\{b_i c_j\}_{i<m,j<\ell}$ is a basis for $S$ over $\efq$ (because the
$b_i$ form a basis for the field $S=F$ over $\ef_{q^{\ell}}$). Hence,
every element of $S$ has a unique expression of the form  
$$
\sum_j c_j \Big(\sum_i\alpha_{i,j} b_i \Big) = \sum_j c_j g_j,
$$
where the $\alpha_{i,j}\in \efq$, and $g_j:=\sum_i\alpha_{i,j} b_i
\in G$ for all $j$.\footnote{In particular, note that the $g_j$ are
uniquely determined.} Define $t\colon S\to G^{\ell}$ by setting 
$$
t\Big(\sum_j c_j g_j\Big):=(g_0,\ldots,g_{\ell-1}),
$$
which is clearly an $\efq$-linear isomorphism. 

Now, if $h=\sum_j\eta_j c_j$ with all $\eta_j$ in $\efq$, then for
$g\in G$ we have 
$$
hg= \sum_j c_j (\eta_j g)\overset{t}{\mapsto} (\eta_0g, \ldots,\eta_{\ell-1}g), 
$$
as required.
\end{proof}

\subsubsection*{Expansion}
For the above instantiation, the expansion bound follows directly from the
general spectral estimate of \cite{KT26}. More precisely, 
\cite[Prop.~3.3]{KT26}, together with the character-sum calculation in the proof
of \cite[Thm.~4.8]{KT26}, applies to any $\efq$-subspace $G$ and to
$H=\ef_{q^\ell}^*$. Consequently, for the normalized adjacency operator
$T$ of $B(G,H)$,
$$
\sigma_2(T)\leq
\sqrt{\frac{1}{q}+\frac{1}{q^\ell-1}},
$$
where $\sigma_2(T)$ denotes the second largest singular value of $T$.
In particular, $\sigma_2(T)=O(q^{-1/2})$.

\subsubsection*{Code parameters for Instantiation 1}

\begin{theorem}\label{thm:R1}
Write $\rg:=\kg/|G|$, $\rh:=\kh/|H|$. Then with Instantiation 1, the
code $\aec(G,H,\kg,\kh)$ has the following parameters:
\begin{itemize}

\item {\bf Underlying field} $F=\ef_{q^{\ell m}}$.\footnote{Recall that
$\ell,m$ are arbitrary positive integers, not required to be
relatively prime.}

\item {\bf Length} $N=|S||H|=q^{\ell m}(q^{\ell}-1)$.

\item {\bf Rate} $R$ satisfying 
$$
R\geq \frac{\rh\rg^{\ell}}{\ell!}.
$$

\item {\bf Relative minimum distance} $\delta$ that, if  $\rg$
and $\rh$ are kept fixed while $q$ tends to infinity, satisfies
$\delta\geq (1-\rg)(1-\rh)-o_q(1)$.

\item {\bf Left degree}
$$
|G|=q^m
=N^{\frac{m}{\ell(m+1)}+o_q(1)}.
$$

\item {\bf Right degree}
$$
|H|=q^\ell-1
=N^{\frac{1}{m+1}+o_q(1)}.
$$

\end{itemize}
\end{theorem}

\begin{proof}
The underlying field, length, and left/right degree parts follow from
the definition, and the rate bound 
follows from Corollary \ref{coro:main}. It remains to consider the
relative minimum distance.
Let
$$
\delta_G:=\frac{|G|-k_G+1}{|G|},
\qquad
\delta_H:=\frac{|H|-k_H+1}{|H|}
$$
denote the relative minimum distances of the two local RS
codes. By the standard expander-code distance bound (cf.~the
combinatorial distance bound in the proof of \cite[Thm.~4.4]{KT26}),
if $\lambda:=\sigma_2(T)$ is the second singular value of the normalized
adjacency operator of $B(G,H)$, then the relative minimum distance
$\delta$ of the global code satisfies
$$
\delta\geq
\delta_G\delta_H-\lambda\sqrt{\delta_G\delta_H}.
$$
For the present instantiation,
$$
\lambda\leq
\sqrt{\frac{1}{q}+\frac{1}{q^\ell-1}},
$$
and therefore
$$
\delta\geq
\delta_G\delta_H-
\sqrt{\delta_G\delta_H}
\sqrt{\frac{1}{q}+\frac{1}{q^\ell-1}}.
$$
In particular, if $\rg$ and $\rh$ are kept fixed
while $q$ tends to infinity, then
$$
\delta\geq (1-\rg)(1-\rh)-o_q(1).
$$
\end{proof}

\begin{remark}\label{rem:params}
{\rm
Observing the code parameters in Theorem \ref{thm:R1}, it can be seen
that a particularly natural choice is $\ell=m$: for fixed $m$, this is the
smallest value of $\ell$ for which the maximum of the left and right
degrees attains its minimum asymptotic exponent $1/(m+1)$. The parameter
$m$ can then be used to trade a lower maximum degree against a weaker
rate lower bound and a larger underlying field.
}
\end{remark}

It is interesting to compare the parameters of Theorem \ref{thm:R1} to
those of the first construction of \cite{KT26}, where $\rg=\rh=:r$,
$\ell=m$, and a different subspace $G$ is used. 
\begin{enumerate}
\item {\bf Comparison of rate bounds.}
Let us write
$R_{\mathrm{KT}}$ for the rate of the code $\aeckt(\cdots)$ considered
in \cite{KT26}, and maintain the symbol $R$ for the rate of
$\aec(\cdots)$ of the current paper. Then, with the above parameters,
Theorem \ref{thm:R1} shows that $R\geq \frac{r^{m+1}}{m!}$, while
\cite[Thm.~4.3]{KT26} gives the bound $R_{\mathrm{KT}}\geq 
\frac{r^{2m+1}}{(2m+1)!}$ for $m\geq 2$. We speculate that the
weaker rate lower bound in \cite{KT26} is \emph{not} because the
original construction of \cite{KT26}, with many different local codes,
is inherently of lower rate, but rather because the bound in
\cite{KT26} is looser.

\item {\bf Comparison of underlying field size.} The field size in the
current paper for the case $\ell=m$ is $|F|=q^{m^2}$. In \cite{KT26},
the splitting field of the linearized polynomial whose roots define $G$ is not
determined explicitly. Rather, only a crude upper bound
on the size of the field $F_+$ over which the code is defined is
specified: $|F_+|\leq q^{m(m+1)p^m}$, where $p$ is the
characteristic. Let us write $N:=q^{m^2}(q^{m}-1)$ for the equal lengths
of the current code and the code of $\cite{KT26}$. Then the current
field size $|F|$ is $N^{1-\frac{1}{m+1}+o_q(1)}$. On the other hand,
the crude upper bound of \cite{KT26} is $|F_+|\leq
N^{p^m+o_q(1)}$. Although the bound of $\cite{KT26}$ is still polynomial
in $N$ if we fix the characteristic $p$ and $m$ (but allow $q$
to grow), the current bound is polynomially \emph{sublinear} in $N$.

\item{\bf Comparison of relative minimum distance.} Since we use the same
expansion-based bound as in \cite{KT26}, the current asymptotic lower
bound is identical to that of \cite{KT26}.
\end{enumerate}

\subsection{Instantiation 2: $G$ is a field}
Instantiation 2 of the current section is similar to the second
instantiation of \cite{KT26}.\footnote{More precisely, \cite{KT26}
considers variants in which $H$ is a
proper multiplicative subgroup, while the same analysis extends naturally
to the full multiplicative-group case.
For simplicity, we focus here on the
full multiplicative-group case, which already captures the main idea
of the instantiation.}
In comparison to Instantiation 1 of the
previous section, we note that while Instantiation 2 is somewhat
conceptually simpler, Instantiation 1 is more flexible. For example, in
Instantiation 1, it is possible to take $\ell=m>1$, resulting in almost 
identical left and right degrees, while this choice is not possible
for Instantiation 2.\footnote{This degree balancing is also not available in Instantiation 2 of
\cite{KT26}. There, the right degree is
$\gamma(q^{m+1}-1)$ for a fixed constant $\gamma$, while the left
degree is $q^m$. Since $\gamma$ is fixed, it cannot compensate for the
additional factor of $q$ in the right degree.}

For a prime power $q$ and {\bf relatively prime} positive integers 
$\ell,m$, let $F:=\ef_{q^{\ell m}}$. As before, to ensure that $H$
below is non-trivial, we also require $q^{\ell}>2$. 

Define $H:=\ef_{q^{\ell}}^*\subseteq F$ and let $G:=\efqm\subseteq
F$. Again, let $S$ be the $H$-submodule of $F$ generated by $G$. 
Then
\begin{equation}\label{eq:sf2}
S\overset{(a)}{=} \Span_{\ef_{q^{\ell}}}(\efqm)\overset{(b)}{=}
\ef_{q^{\ell}}[\efqm^*]\overset{(c)}{=}\ef_{q^{\ell}}(\efqm)\overset{(d)}{=}
\ef_{q^{\ell m}}=F,
\end{equation}
where $(a)$ is by Proposition \ref{prop:fph}, $(b)$ holds since any
monomial in variables from $\efqm^*$ is itself an element of
$\efqm^*$, $(c)$ holds since $\efqm$ is a finite set of algebraic elements
over $\ef_{q^{\ell}}$, and (d) holds since $\ell,m$ are relatively
prime. 

\begin{lemma}\label{lemma:isom2}
The triple $(F,G,H)$ of Instantiation 2 is $(q,\ell)$-admissible. 
\end{lemma}

\begin{proof}
It is only required to prove the existence of the $\efq$-linear
isomorphism $t\colon  S\to G^{\ell}$. 
Any basis $(c_0,\ldots,c_{\ell-1})$ for
$\ef_{q^{\ell}}/\efq$ is also a basis for $F=\ef_{q^{\ell m}}$ over
the field $G=\efqm$,\footnote{Considering dimensions, it is sufficient
to show that $c_0,\ldots,c_{\ell-1}$ span $\ef_{q^{\ell m}}$ over
$\efqm$. Every element $\gamma\in \ef_{q^{\ell 
m}}=\ef_{q^{\ell}}\efqm$ can be written as a finite sum
$\gamma=\sum_i u_i v_i$, with all $u_i\in\ef_{q^{\ell}}$ and all $v_i\in
\efqm$, similarly to part (b) of \eqref{eq:sf2}. Writing $u_i=\sum_j
\alpha_{ij}c_j$ with all $\alpha_{ij}\in \efq$, we obtain
$\gamma=\sum_j c_j\big(\sum_i \alpha_{ij}v_i\big)$, as required.} so
that every element of $S=F$ has a unique representation of the
form $\sum_{i=0}^{\ell-1} g_ic_i$, with all 
$g_i\in G$. Define 
$$
t:\sum_{i=0}^{\ell-1} g_ic_i\mapsto (g_0,\ldots, g_{\ell-1}).
$$
For $h\in \ef_{q^{\ell}}$, write $h=\sum_i\eta_i c_i$ with all $\eta_i$
in $\efq$. Then for $g\in G$, it holds that
$$
t(hg)=t\Big(\sum_i (\eta_ig) c_i\Big)=(\eta_0g,\ldots,\eta_{\ell-1}g),
$$
as required. 
\end{proof}

\subsubsection*{Expansion}
Although Instantiation 2 is similar to the second instantiation of
\cite{KT26} in that $G$ is a field, its expansion analysis is the same
as for Instantiation 1 above. The reason is that here
$H=\ef_{q^\ell}^*$ is the full multiplicative group of the subfield
$\ef_{q^\ell}$. Thus Proposition~3.3 of \cite{KT26}, together with the
additive-character orthogonality calculation in the proof of
Theorem~4.8  therein, applies directly. Consequently, if $T$ denotes
the normalized adjacency operator of $B(G,H)$, then its second largest
singular value satisfies
$$
\sigma_2(T)\leq
\sqrt{\frac{1}{q}+\frac{1}{q^\ell-1}}.
$$
In particular, $\sigma_2(T)=O(q^{-1/2})$.

We note that this differs from the expansion analysis of the second
instantiation of \cite{KT26}, where $H$ is a proper multiplicative
subgroup and a Gauss-sum estimate is therefore required instead of the
above orthogonality argument.

\subsubsection*{Code parameters for Instantiation 2}

\begin{theorem}\label{thm:R2}
Write $\rg:=\kg/|G|$, $\rh:=\kh/|H|$. Then with Instantiation 2, the
code $\aec(G,H,\kg,\kh)$ has the following parameters:
\begin{itemize}

\item {\bf Underlying field} $F=\ef_{q^{\ell m}}$.\footnote{Recall
that in Instantiation 2, 
$\ell,m$ are two relatively prime positive integers.}

\item {\bf Length} $N=|S||H|=q^{\ell m}(q^{\ell}-1)$.

\item {\bf Rate} $R$ satisfying 
$$
R\geq \frac{\rh\rg^{\ell}}{\ell!}.
$$

\item {\bf Relative minimum distance} $\delta$ that, if  $\rg$
and $\rh$ are kept fixed while $q$ tends to infinity, satisfies
$\delta\geq (1-\rg)(1-\rh)-o_q(1)$.

\item {\bf Left degree}
$$
|G|=q^m
=N^{\frac{m}{\ell(m+1)}+o_q(1)}.
$$

\item {\bf Right degree}
$$
|H|=q^\ell-1
=N^{\frac{1}{m+1}+o_q(1)}.
$$

\end{itemize}
\end{theorem}

The proof is the same as that of Theorem \ref{thm:R1}. Similarly to
Remark \ref{rem:params}, a particularly natural choice is $\ell=m+1$: since
$\ell=m$ is 
excluded by the requirement $\gcd(\ell,m)=1$, this is the smallest
value of $\ell$ above $m$, and it achieves the minimum asymptotic exponent
$1/(m+1)$ for the maximum of the left and right degrees. The parameter
$m$ can then be used to trade a lower maximum degree against a weaker
rate lower bound and a larger underlying field.

Let us now compare the parameters of Theorem \ref{thm:R2} to
those of the second construction of \cite{KT26} with $H$ the full
multiplicative group, where $\rg=\rh=:r$, and
$\ell=m+1$.
\begin{enumerate}
\item {\bf Comparison of rate bounds.}
As before, we write 
$R_{\mathrm{KT}}$ for the rate of the code $\aeckt(\cdots)$ and
maintain the symbol $R$ for the rate of 
$\aec(\cdots)$. Then, with the above parameters,
Theorem \ref{thm:R2} shows that $R\geq \frac{r^{m+2}}{(m+1)!}$, while
\cite[Thm.~5.3]{KT26} gives the bound $R_{\mathrm{KT}}\geq 
\frac{r^{2m+2}}{(2m+1)!}$.

\item {\bf Comparison of underlying field size.} The field size in the
current paper for the case $\ell=m+1$ is $|F|=q^{m(m+1)}$, while that
of \cite{KT26} is $|F_+|=|F|^2=q^{2m(m+1)}$.

\item{\bf Comparison of relative minimum distance.} Again, since we use the same
expansion-based bound as in \cite{KT26}, the current asymptotic lower
bound is identical to that of \cite{KT26}.
\end{enumerate}

\section{Conclusions and open questions}\label{sec:conc}
In this paper we considered the algebraic expander codes of
\cite{KT26}, while replacing the vertex-dependent local codes by two
uniform local codes. We showed that the resulting codes retain positive
asymptotic rate even when the local rates are arbitrarily small, and
obtained substantially stronger rate lower bounds than those proved for
the corresponding constructions of \cite{KT26}. The proof proceeds by
embedding a product of a punctured Reed--Muller code and a
Reed--Solomon code in the global code. We also gave two explicit
instantiations and compared their parameters with the corresponding
constructions of \cite{KT26}. In particular, the first instantiation
allows the underlying field to be smaller than in the
corresponding construction of \cite{KT26}.

A first natural question is whether the rate lower bounds obtained in
this paper can be improved. Already in the case where the row local
code has dimension one, our proof only lower bounds the dimension of the space
$\bigcap_{h\in H}V_h$ by exhibiting a punctured Reed--Muller code
embedded in it. It would be interesting to determine the dimension of
this intersection more accurately, or to identify larger structured
subspaces contained in it. Similarly, for general dimension of the
row local code, our argument embeds a product of this punctured
Reed--Muller code and the row local code in the global
code, and it is not clear whether this accounts for all of the
dependencies among the local constraints. A better understanding of
these spaces may lead to stronger rate bounds.

A second open question concerns the local degrees. As in \cite{KT26},
the local degrees in our explicit instantiations are polynomially
sublinear in the block length, but are not polylogarithmic. It would be
interesting to obtain analogous constructions with substantially
smaller local degrees, while retaining positive rate and relative
distance. 

Finally, the appendix considers the question of local testability. We
show that the natural tester, which selects a random side and then a random local constraint on that side
and checks whether it is satisfied, fails both for our uniform
construction and for the original construction of \cite{KT26}. This
does not rule out the possibility that these codes are locally
testable with respect to a different tester. It remains open whether
such a tester exists, or whether a modification of the construction
can yield local testability while retaining the rate and distance
properties considered here.

\section*{AI disclosure}
There has been substantial use of ChatGPT, primarily GPT-5.6 Sol under a Plus subscription, during this work, over many interactions. The work began
with the human authors' idea to examine algebraic expander codes with
uniform local codes, to think of codewords as matrices, and to
investigate the case $\kh=1$, as it was clear that in this case the
automorphism groups of the column RS codes make many of the column
constraints redundant. We next asked the LLM to compute some
numerical results, and after asking it for an explanation, it eventually
produced the argument that became the core of Section 5, including the
introduction of the spaces $V_h$ for the field case, and later for the
vector space case. The idea for the simplified vector space definition
of $G$ is due to the human authors, as well as the idea to introduce
admissible triples through the isomorphism $t$, in order to unify both
instantiations.

The mathematical ideas and results of the appendix were proposed by
the LLM; our contribution there lies in the presentation and
verification, and in unifying the proofs for the original KT
construction and the uniform construction. The LLM was used extensively
in writing the introduction, through a long dialogue and human re-phrasing. On the
other hand, the bulk of the paper was written by the human authors,
with the LLM used for proofreading and corrections. We
take full responsibility for the correctness of the results and for
the quality of the exposition.

\appendix

\section*{Appendix}

\section{The natural tester fails}\label{app:tester}
One of the questions raised in \cite[Sec.~7]{KT26} is the {\it
local testability} (see, e.g., \cite[Def.~1.1]{BS10}) of the codes
$\aeckt(\alpha,G,H,\kg,\kh)$. Naturally, the same question arises 
also for the construction $\aec(G,H,\kg,\kh)$ with uniform local
codes. While we do not have a clear answer to this question for
either of the codes, in this appendix it is at least shown that the
``natural tester'' fails for both codes. Here, the natural tester refers to
randomly drawing a side of the graph defining the code (each with probability
$1/2$), randomly drawing one local code in the selected
side, and checking inclusion in the selected local code. Using the
terminology of \cite{BS10}, when $\rg,\rh$ are fixed constants in
$(0,1)$, the following theorem shows that the natural tester fails
strong soundness. Moreover, it fails ordinary soundness for every
fixed distance threshold below the asymptotic
expander-based lower bound on the relative minimum distance of the
codes. 

\begin{theorem}[Failure of the natural tester]\label{thm:nltc}
Suppose that $(F,G,H)$ is $(q,\ell)$-admissible with
$\ell\geq 2$ and $m:=\dim_{\efq}(G)\geq 2$. Assume also that 
$(\ell-1)(q-1)<\kg<|G|$, noting that $(\ell-1)(q-1)=o_q(|G|)$. Let
$S$ be the $H$-submodule of $F$ generated by $G$. Then there exists a matrix $y\in F^{S\times H}$ such that 

\begin{enumerate}

\item For both $\aec(G,H,\kg,\kh)$ and $\aeckt(\alpha,G,H,\kg,\kh)$,
the probability that $y$ does not pass the natural test equals 
$$
P(q,\ell):=\frac{1}{2}\cdot \frac{q-1}{|H|}=\frac{1}{2}\cdot
\frac{q-1}{q^{\ell}-1}, 
$$
and therefore tends to zero as $q$ increases.

\item The distance of $y$ from both $\aec(G,H,\kg,\kh)$ and
$\aeckt(\alpha,G,H,\kg,\kh)$ is large. In detail, writing $N=|H||S|$ for the
length of both codes, it holds that for any codeword $c$ of either
code, 
$$
\frac{\dH(y,c)}{N}\geq (1-\rg)\Big(1-\rh+\frac{1}{|H|}\Big)
= (1-\rg)(1-\rh+o_q(1)), 
$$
where $\dH(\cdot,\cdot)$ stands for Hamming distance. In particular,
if $\rg,\rh$ are fixed constants in $(0,1)$, this gives a positive
constant lower bound on the relative distance of
$y$ from both codes that asymptotically coincides with the
expander-based lower bound on the relative minimum distance.

\end{enumerate}

\end{theorem}

\begin{proof}
{\bf The Definition of $y$.} Let
$$
Q(X_0,\ldots, X_{\ell-1}):=
X_0^{\kg-(\ell-1)(q-1)}\prod_{i=1}^{\ell-1}
(X_0^{q-1}-X_i^{q-1})\in\efq[X_0,\ldots, 
X_{\ell-1}].  
$$
This is a homogeneous polynomial of degree $\kg$ whose
only non-zero in $\mathbb{P}^{\ell-1}(\efq)$ is the class
$(1:0:\ldots:0)$, since $\kg-(\ell-1)(q-1)>0$.  
Define a column $v\in F^S$ by letting $v(s):=Q(t(s))$ for all
$s\in S$, where $t\colon S\to G^{\ell}$ is the isomorphism from Definition \ref{def:admis}. Define the matrix $y\in F^{S\times H}$ by first copying $v$
on all $|H|$ columns, and then de-permuting. 

{\bf Proof of part 1 for $\aec(G,H,\kg,\kh)$.}
By construction, all
$H$-checks are satisfied, that is, condition 2 of Definition
\ref{def:c} holds for all $\kh\geq
1$.\footnote{Here, we used the fact that $C_H$ is an
RS code, and therefore contains constant vectors.}  Let us now consider condition 1 of Definition
\ref{def:c}. Fix $h\in H$. After de-permuting $v$, in column $h^{-1}$
of $y$ we have the function
$s \mapsto v(hs)$, as in the proof of Lemma \ref{lemma:c1}. Again,
when the coordinate $s$ runs on a coset $d+G$, 
the argument of $v$ runs on $hd+hG$, and this part of $v$ is
required to be in $\cg$. Write $t(hd)=(\nu_0,\ldots,\nu_{\ell-1})$
with all $\nu_i\in G$ and $h=\sum_i \eta_i c_i$ with all
$\eta_i\in \efq$.\footnote{Note that here the $c_i$ are the basis of 
$\ef_{q^{\ell}}/\efq$ from Definition \ref{def:admis}.} Then for $g\in
G$, we have 
$$
t(hd+hg)=(\nu_0+\eta_0g,\ldots,\nu_{\ell-1}+\eta_{\ell-1}g).
$$
Let 
$$
u(X):=Q(\nu_0+\eta_0X,\ldots,\nu_{\ell-1}+\eta_{\ell-1}X)\in F[X],
$$
so that $Q\big(t(hd+hg)\big)=u(g)$. Then $\deg(u)\leq \kg$, and,
moreover, the coefficient of $X^{\kg}$ in $u(X)$ equals
$Q(\eta_0,\ldots,\eta_{\ell-1})$.  

Let us call $h$ {\it special} if the projective class of
$(\eta_0,\ldots,\eta_{\ell-1})$ is $(1:0:\ldots:0)$, and 
{\it non-special} otherwise. Clearly, there are exactly $q-1$ special
choices of $h$ in $H$, and the remaining $q^{\ell}-q$ are
non-special. For all non-special $h$, all the $G$-checks in
column $h^{-1}$ are satisfied, because each such check ``sees'' the
evaluation vector of a polynomial of degree strictly smaller than
$\kg$, as the coefficient of $X^{\kg}$ in $u(X)$ is zero. Also, for
all special $h$, all the $G$-checks in column 
$h^{-1}$ fail, as no polynomial of degree $\kg\leq |G|-1$ can have the
same evaluation vector as a polynomial of degree $\leq \kg-1$ on a set
of size $|G|$.

To conclude, the probability that $y$ does not pass the natural test
equals 
$$
P(q,\ell)=\frac{1}{2}\cdot \frac{q-1}{|H|}=\frac{1}{2}\cdot
\frac{q-1}{q^{\ell}-1}, 
$$
as required. 

{\bf Proof of part 1 for $\aeckt(\alpha,G,H,\kg,\kh)$.} The proof is
essentially the same, with some small required modifications.
Although condition 2 of Definition \ref{def:d}
involves many different RS codes, all these RS codes do
contain constant vectors, so that this condition is again
satisfied by $y$.

In condition 1 of Definition \ref{def:d}, the evaluation domain for
the coset $d+G$ at column $h^{-1}$  is not $G$, but
rather $h^{-1}\alpha+d+G$. However, this can be easily handled by now
defining $u(X)$ as
$$
u(X):=Q\big(\nu_0+\eta_0(X-(h^{-1}\alpha+d)),\ldots,\nu_{\ell-1}+
\eta_{\ell-1}(X-(h^{-1}\alpha+d))\big)\in 
F_+[X], 
$$
so that $Q\big(t(hd+hg)\big)=u(g+h^{-1}\alpha+d)$. As before, $\deg(u)\leq \kg$, and,
moreover, the coefficient of $X^{\kg}$ in $u(X)$ equals
$Q(\eta_0,\ldots,\eta_{\ell-1})$. The rest of the probability analysis
is the same as before.

{\bf Proof of part 2 for $\aec(G,H,\kg,\kh)$.} Let
$c\in \aec(G,H,\kg,\kh)$. For any special $h$, let $w\in F^S$ be column $h^{-1}$
of $y-c$, and for any $d\in D$, let $w':=w|_{d+G}$ be the restriction of $w$ to the
coset $d+G$. Then $w'$ is the difference between the evaluation vectors
of two polynomial functions of $g\in G$, one of degree $\kg$, and the
other of a strictly smaller degree. Hence its weight is at least
$|G|-\kg$. Summing over all cosets $d+G$ in $S$, we obtain that the 
Hamming weight of $w$, $\wH(w)$, satisfies
$$
\wH(w)\geq \Delta:=\frac{|S|}{|G|}(|G|-\kg).
$$
Instead of just multiplying by the number of special columns, we
proceed in a different way, in order to obtain a higher lower bound on
the Hamming distance between $y$ and $c$.

The above argument shows that there is at least one column of $y-c$
of weight at least $\Delta$. Hence, there is also at least one
column of $\pi(y-c)$ of weight at least $\Delta$, so that the number
of non-zero rows of $\pi(y-c)$ is at least $\Delta$. The rows of $\pi
y$ are constant, while the rows of $\pi c$ are evaluation vectors of
polynomials of degree $\leq \kh-1$. Hence, the rows of $\pi(y-c)$ are
also evaluation vectors of polynomials of degree $\leq \kh-1$. Therefore,
\begin{multline*}
\dH(y,c)=\wH(y-c)=\wH(\pi(y-c))\geq\\ (\text{num.~non-zero rows in
}\pi(y-c))\cdot (|H|-\kh+1)\geq \Delta\cdot
(|H|-\kh+1)\\=\frac{|S|}{|G|}(|G|-\kg)\cdot (|H|-\kh+1).
\end{multline*}
Dividing by the length $N=|S||H|$ in order to bound 
the relative distance, we obtain 
$$
\frac{\dH(y,c)}{N}\geq  (1-\rg)\Big(1-\rh+\frac{1}{|H|}\Big),
$$
as required.

{\bf Proof of part 2 for $\aeckt(\alpha,G,H,\kg,\kh)$.} 
Take some
$c\in \aeckt(\alpha,G,H,\kg,\kh)$. Using almost the same argument as
in the previous part, it can be shown that $y-c$ (and hence also
$\pi(y-c)$) has at 
least one column of weight $\Delta=\frac{|S|}{|G|}(|G|-\kg)$; the only
difference is that instead of ``functions of $g$'' there, now we have
``functions of $g+h^{-1}\alpha+d$''. Although
the row codes of part 2 of Definition \ref{def:d} are different,
exactly the same argument of the previous part shows that each
non-zero row of $\pi(y-c)$ contributes at least $|H|-\kh+1$ to the
total weight, because the constant row and the row of $\pi c$ belong
to the same row-dependent RS code.  We therefore arrive at the
same lower bound on the weight of $y-c$. 
\end{proof}

\bibliographystyle{alpha}
	\bibliography{bibliography_x}

@misc{KT26,
  author = {Swastik Kopparty and Itzhak Tamo},
  title  = {Algebraic Expander Codes},
  year   = {2026},
  note   = {Preprint, current version available at
            \url{https://www.math.toronto.edu/swastik/alg-expander-code.pdf}}
}

@article{Tan81,
  author  = {R. Michael Tanner},
  title   = {A Recursive Approach to Low Complexity Codes},
  journal = {IEEE Transactions on Information Theory},
  volume  = {27},
  number  = {5},
  pages   = {533--547},
  year    = {1981},
  doi     = {10.1109/TIT.1981.1056404}
}

@article{SS96,
  author  = {Michael Sipser and Daniel A. Spielman},
  title   = {Expander Codes},
  journal = {IEEE Transactions on Information Theory},
  volume  = {42},
  number  = {6},
  pages   = {1710--1722},
  year    = {1996},
  doi     = {10.1109/18.556667}
}

@book{Rot02,
  author    = {Joseph J. Rotman},
  title     = {Advanced Modern Algebra},
  publisher = {Prentice Hall},
  address   = {Upper Saddle River, NJ},
  year      = {2002},
  isbn      = {0-13-087868-5},
  note      = {Second printing, 2003}
}

@inproceedings{DLZ25,
  author    = {Irit Dinur and Siqi Liu and Rachel Yun Zhang},
  title     = {New Codes on High Dimensional Expanders},
  booktitle = {40th Computational Complexity Conference (CCC 2025)},
  series    = {Leibniz International Proceedings in Informatics (LIPIcs)},
  volume    = {339},
  pages     = {27:1--27:42},
  publisher = {Schloss Dagstuhl -- Leibniz-Zentrum f{\"u}r Informatik},
  year      = {2025},
  doi       = {10.4230/LIPIcs.CCC.2025.27}
}

@techreport{BS10,
  author      = {Eli Ben-Sasson},
  title       = {Limitation on the Rate of Families of Locally Testable Codes},
  institution = {Electronic Colloquium on Computational Complexity},
  number      = {TR10-123},
  year        = {2010}
}

@article{DELLM26,
  author  = {Irit Dinur and Shai Evra and Ron Livne and
             Alexander Lubotzky and Shahar Mozes},
  title   = {Good Locally Testable Codes},
  journal = {Annals of Mathematics},
  volume  = {203},
  number  = {2},
  pages   = {511--553},
  year    = {2026},
  doi     = {10.4007/annals.2026.203.2.3}
}

\end{document}